\pdfoutput=1
\documentclass[11pt]{article}
\usepackage[T1]{fontenc}
\usepackage{lmodern}
\usepackage[a4paper,margin=25mm]{geometry}
\usepackage{amsmath,amssymb,graphicx,booktabs,longtable,array,calc}
\usepackage[hidelinks]{hyperref}
\title{ICE-CP2K: Variational Coupling and Dual-Window Potential Referencing for Implicit Continuum Electrolytes in Gaussian and Plane Wave DFT}
\author{\normalsize Yichen Zhang\textsuperscript{1,2*}, Jiawen Li\textsuperscript{1}, Hantao Zeng\textsuperscript{1}, Heng Qu\textsuperscript{3}, and Zhiao Yu\textsuperscript{1*}}
\date{}
\begin{document}
\maketitle
\vspace{-2.5em}
\begin{center}\small
\textsuperscript{1}Materials Core Team, Xiaomi Corporation, Beijing 100085, China\\
\textsuperscript{2}Institute of Applied Chemistry, Department of Chemical Engineering, Tsinghua University, Beijing 100084, China\\
\textsuperscript{3}Technology Committee, Xiaomi Corporation, Beijing 100085, China\\[.4em]
*Corresponding authors: \href{mailto:zhang-yc23@mails.tsinghua.edu.cn}{zhang-yc23@mails.tsinghua.edu.cn}; \href{mailto:yuzhiao@xiaomi.com}{yuzhiao@xiaomi.com}
\end{center}
\begin{abstract}
Electrochemical interfaces are governed by the coupled response of electrode electrons, solvent polarization, and mobile ionic screening. In periodic density functional theory, capturing this coupling requires self-consistent electronic--electrolyte convergence, smooth energy derivatives for forces, and a well-defined liquid-phase electrode-potential reference. To this end, we present ICE-CP2K, a variational continuum-electrolyte implementation in the Gaussian and plane wave (GPW) framework of CP2K. When reaction fields are reused, we re-solve the Poisson--Boltzmann (PB) equation at the current density to check the first orbital gradient and PB residual, falling back to strict solves if a trial fails. Piecewise \(C^{2}\) smoothing regularizes cavity-area derivatives near zero gradient, while a dual-window electrolyte reference supports constant-potential calculations with analytic reference-response forces. For clean and water-covered MgO(100), endpoint energies agree to within \(4.17\times 10^{-9}\) and \(5.15\times 10^{-10}\) Ha, respectively, with reference calculations employing strict PB solves at every evaluation. In a complementary test, cavity-area smoothing eliminates a period-two self-consistent-field oscillation in mirror-symmetric Li. For constant-potential calculations on Al(100), both electrolyte windows satisfy the flatness, agreement, and ion-accessibility criteria, and the window-corrected surface-normal force agrees with Richardson-extrapolated finite differences to within \(1.8\times 10^{-8}\) Ha/bohr. The full analytic forces also yield a converged fixed-cell BFGS relaxation of the Al(100) slab.

\end{abstract}
\section{Introduction}\label{introduction}

The charge distribution at an electrochemical interface is governed by three coupled factors: solvent polarization, ionic screening, and the electronic charge carried by the electrode. Continuum solvation models partition the solute region using density-dependent cavities and solvent-aware interfaces \cite{andreussi2012,andreussi2019}, describe dielectric polarization including saturation under strong interfacial fields \cite{gunceler2013}, and capture ionic screening including finite ionic size \cite{borukhov1997}. Joint density functional theory further combines these elements into a unified variational problem: at a prescribed electronic chemical potential, the equilibrium electron number is determined by stationarity of the grand potential with respect to the electron count \cite{letchworth2012,sundararaman2017gc}.

This variational approach is widely used in plane-wave codes, where JDFTx provides native joint density functional theory and grand-canonical calculations \cite{sundararaman2017gc,sundararaman2017jdftx}. CP2K follows a complementary discretization: the Gaussian and plane wave (GPW) method expands molecular orbitals in atom-centered Gaussian basis functions while representing densities and potentials on real-space grids, enabling direct minimization of the electronic free energy via orbital transformation (OT) \cite{kuhne2020,vandevondele2003ot}. However, the existing self-consistent continuum solvation (SCCS) implementation in CP2K \cite{chai2025} does not couple mobile ionic screening self-consistently with the electronic density, whereas its built-in constant-potential approach \cite{chai2024} compensates electrode charge using a planar counter-charge sheet. Bridging the two requires coupling mobile ionic screening self-consistently with the electronic density and establishing an explicit, verifiable liquid-phase electrode-potential reference under grand-canonical electron exchange.

Implementing this coupling exposes three numerical and physical subtleties that are easily overlooked. First, when a reaction field is reused across consecutive orbital-optimization steps, a small orbital gradient at the end of a frozen-field update block indicates stationarity only in the previous reaction field; joint convergence requires checking the orbital gradient with PB re-solved at the same density. Second, the cavity surface-energy integrand contains the norm of the cavity-shape gradient, which is nondifferentiable at zero gradient, leaving the unit surface normal undefined and corrupting both the electronic effective potential and analytic nuclear forces. Third, a vacuum-free periodic cell filled entirely with continuum electrolyte has no vacuum plateau; when the diffuse layers of periodic images overlap, even a locally flat liquid-phase potential can exhibit a uniform offset relative to the model bulk-electrolyte reference.

To resolve these three issues, we implement ICE-CP2K within the GPW framework of CP2K through coordinated convergence criteria, variational smoothing, and potential referencing (Fig.~\ref{fig:1}): first, we pair reaction-field reuse with re-solving the PB equation at the current electron density to the specified tolerance and fallback protection, assessing electronic--electrolyte self-consistency using both the post-refresh first orbital gradient and the matched PB residual; second, we smooth the cavity-area integrand near zero gradient using a piecewise \(C^{2}\) polynomial so that the weighted surface normal approaches zero continuously; and third, we introduce a dual-window reference formed by averaging the planar-averaged electron electrostatic potential energy over two liquid sampling intervals inside the electrolyte, enforcing intra-window flatness, inter-window agreement, and ion-accessibility checks to separate intra-cell reference quality from finite-cell bulk offsets, while accounting for the reference-potential response in constant-potential atomic forces. We subsequently verify separate components and model combinations across analytic benchmarks, neutral molecules, oxide slabs, and metallic electrodes.

\section{Methods}\label{methods}

\subsection{Variational Free Energy and Generalized Poisson--Boltzmann Equation}\label{variational-free-energy-and-generalized-poissonboltzmann-equation}

Hartree atomic units are used throughout unless stated otherwise. Let \(n_{\mathrm{val}}\) denote the valence electron number density and \(\rho_{Z}\) the Gaussian ionic core source density; following the program sign convention, \(\rho_{Z}\) is negative, yielding a combined source density \(\rho = n_{\mathrm{val}} + \rho_{Z}\) corresponding to a physical charge density of \(- e\rho\) (with \(e > 0\)). If \(\psi\) is the electrostatic potential (in V when converted to SI units), the electrostatic potential energy of an electron is \(\phi = - e\psi\), with the PB model fixing its zero in the infinite bulk electrolyte (\(\phi_{\mathrm{bulk}} = 0\), hereafter the bulk-electrolyte reference). Under linear dielectric response, the total free energy reads

\begin{align*}
A[n_{\mathrm{val}},\phi] &= A_{\mathrm{KS}} + A_{\mathrm{el}} + A_{\mathrm{ion}} + A_{\mathrm{cav}}, \\
A_{\mathrm{el}} &= \int\left( \rho\phi - \frac{\varepsilon}{8\pi}|\nabla\phi|^{2} \right)d^{3}r - \frac{1}{2}\int\rho\phi_{\mathrm{vac}}\, d^{3}r, \\
A_{\mathrm{ion}} &= \int S_{\mathrm{ion}}\, g(\phi)\, d^{3}r.
\end{align*}

where \(A_{\mathrm{KS}}\) is the Kohn--Sham free energy of the solute in vacuum---which for the finite-temperature metallic calculations is the Mermin free energy including the electronic entropy term \(-T_{\mathrm{el}}S_{\mathrm{el}}\), with the same entropy convention carrying through to \(\Omega_0\) and \(\Omega_{\mathrm{win}}\) in Sec.~2.4---and the last term of \(A_{\mathrm{el}}\) subtracts the vacuum Coulomb energy already included in \(A_{\mathrm{KS}}\). At fixed electron number, functional differentiation with respect to the electron density yields the constrained Euler--Lagrange condition \(\delta A/\delta n_{\mathrm{val}}(\mathbf r)=\mu_{\mathrm{KS}}\), where \(\mu_{\mathrm{KS}}\) is the scalar Lagrange multiplier (and, for the finite-temperature metal, the Fermi--Dirac chemical potential). The spatially varying Kohn--Sham effective potential is \(v_{\mathrm{KS}}(\mathbf r)=v_{\mathrm{KS}}^{\mathrm{vac}}(\mathbf r)+v_{\mathrm{solv}}(\mathbf r)\), with the solvent contribution given by \(v_{\mathrm{solv}}=\delta(A_{\mathrm{el}}+A_{\mathrm{ion}}+A_{\mathrm{cav}})/\delta n_{\mathrm{val}}\) evaluated at the stationary electrostatic potential energy. Stationarity with respect to \(\phi\) at fixed density yields the generalized Poisson--Boltzmann (PB) equation

\[- \nabla \cdot (\varepsilon\nabla\phi) = 4\pi(\rho + \rho_{\mathrm{ion}}),\quad\quad\rho_{\mathrm{ion}} = S_{\mathrm{ion}}g'(\phi).\]

Linear ionic screening corresponds to \(g = - \varepsilon_{b}\phi^{2}/(8\pi\lambda_{D}^{2})\), where \(\varepsilon_{b}\) is the bulk relative permittivity and \(\lambda_{D}\) is the Debye screening length. For a symmetric \(z:z\) electrolyte with bulk ion number density \(c_{b}\) for each species and steric packing fraction \(\theta = 2c_{b}d_{\mathrm{ion}}^{3}\), the finite-size ionic free-energy density is \(g = - k_{B}T(2c_{b}/\theta)\ln[ 1 + 2\theta\sinh^{2}(\beta z\phi/2)]\) \cite{borukhov1997}, where \(\beta = 1/(k_{B}T)\). Taking the limit \(\theta \rightarrow 0\) recovers the point-ion nonlinear response.

Two cavity formulations are supported. The local cavity passes the cavity-defining density \(n = n_{\mathrm{val}} - \rho_{Z}\) through the switching function \(S(n) = \frac{1}{2}\operatorname{erfc}[\ln(\max(n/n_c,10^{-4}))/(\sqrt{2}\,\sigma)]\), setting \(S_{\mathrm{ion}} = S\) and \(\varepsilon = 1 + (\varepsilon_{b} - 1)S\) directly. The nonlocal cavity starts from the same switching function, \(S_{\mathrm{vdW}}(n) = S(n)\), in a two-stage construction (Fig.~\ref{fig:1}b(iii)): periodic convolution kernels of distinct radii spatially average \(1 - S_{\mathrm{vdW}}\) before applying switching functions to generate the solvent and ion shape functions \(S_{\mathrm{solv}}\) and \(S_{\mathrm{ion}}\); a second stage then constructs the dielectric shape function \(S_{\mathrm{diel}}\) and the cavitation-surface shape function \(S_{\mathrm{cav}}\) from \(S_{\mathrm{solv}}\). This separates the spatial scales of the dielectric boundary, ion-exclusion zone, and cavitation surface. The fixed-\(N\) analytic nuclear force combines the standard GPW basis-response (Pulay) contribution with \(v_{\mathrm{solv}}\) in the Kohn--Sham matrix and the explicit nuclear-coordinate dependence of the solvent functional through the Gaussian core density \(\rho_{Z}\); for the nonlocal cavity, density derivatives propagate backward through both stages via the chain rule using adjoint convolutions, supplying both the Kohn--Sham effective potential and analytic nuclear forces.

The field-dependent nonlinear dielectric model retains the vacuum field energy and replaces the linear polarization term with a polarization free energy of a Gaussian-smeared electric field. This polarization functional incorporates Langevin rotational orientation of permanent solvent dipoles, induced electronic polarization, and local-field corrections, reducing to the linear bulk susceptibility in weak fields and saturating smoothly in strong fields \cite{gunceler2013}. Varying with respect to the electrostatic potential energy applies the adjoint of the smearing operator to the polarization density. The resulting nonlinear PB equation is solved by an inexact Newton method with backtracking line search; when ionic screening is present, each Newton step yields a symmetric positive-definite linear system solved via preconditioned conjugate gradients. Salt-free neutral periodic systems fix the cell-averaged potential to remove the constant zero mode. Joint stationarity of this free-energy functional with respect to both electron density and potential underpins variational consistency of the effective potential and nuclear forces; preserving electronic--electrolyte self-consistency while reducing full PB solves during orbital optimization requires dedicated coupling criteria, as detailed next.

\subsection{Joint Convergence Criteria for Orbital Optimization and Reaction-Field Coupling}\label{joint-convergence-criteria-for-orbital-optimization-and-reaction-field-coupling}

Electronic--electrolyte self-consistency requires the orbital gradient and the PB residual to satisfy their respective tolerances at the same electron density. For the integer-occupation orbital transformation (OT) used here, the electronic criterion is the preconditioned RMS orbital gradient \(g_{\mathrm{orb}}=\sqrt{|g^{\mathsf T}Pg|/(n_{\mathrm{AO}}k)}\) in atomic units (compared against \texttt{EPS\_SCF}), where \(g\) is the orbital gradient, \(P\) is the OT preconditioner, \(n_{\mathrm{AO}}\) is the number of atomic basis functions, and \(k\) is the total number of optimized orbitals. Letting \(r\) denote the residual of the discretized PB equation and \(M^{-1}\) its preconditioner, the reciprocal-space linear PB conjugate-gradient solver first checks the volume-normalized \(L_2\) norm \(\bigl(V^{-1}\int |M^{-1}r|^2\,d^3r\bigr)^{1/2}\) (cell volume \(V\)) and then confirms the real-space maximum \(\max_{\mathbf r}|M^{-1}r(\mathbf r)|\), while the nonlinear Newton solver evaluates this maximum directly at each Newton iterate; strict solves require \(\max_{\mathbf r}|M^{-1}r(\mathbf r)|\le \texttt{EPS\_SCCS}\) in Ha.

To avoid re-solving the PB equation at every electronic evaluation during fixed-electron-number calculations with integer occupations, ICE-CP2K provides two reaction-field reuse strategies---blockwise updates and line-search tangent trials (input keywords are listed in Appendix A)---both of which check the orbital gradient and PB residual at the same density after re-solving PB. In the blockwise update path for linear dielectrics, outer self-consistent-field (SCF) iterations group multiple OT steps into an update block: at the start of each block, the cavity is rebuilt and the PB equation is re-solved at the current electron density \(n_{0}\) to the specified tolerance. Denoting by \(B[n_{\mathrm{val}}]\) the solvent free energy at the stationary reaction field, both the line-search energy and orbital gradient inside the block share the same first-order expansion \(B[n_{0}] + \int v_{\mathrm{solv}}[n_{0}](n_{\mathrm{val}} - n_{0})\, d^{3}r\), while vacuum terms are evaluated at the current density. Consequently, the orbital gradient at the end of a block reflects only stationarity of this approximate functional rather than the full coupled free energy. We therefore assessed electronic convergence using the first orbital gradient after re-solving the PB equation at the current electron density to the specified tolerance, together with the PB residual at that same density (Fig.~\ref{fig:1}b(i)).

In an archived experimental implementation used for the water-covered MgO(100) calculation, a trial with a limited number of Newton steps late in the SCF iteration was attempted on non-strict updates. Such a trial field is accepted only if its full PB residual meets the convergence tolerance and does not exceed the starting residual; otherwise, the solver restarts from the most recently accepted electrostatic potential energy and re-solves the PB equation at the current density to the specified tolerance. In either case, final convergence is assessed only after re-solving PB at the current density, as examined on clean and water-covered oxide slabs in Sec. 3.1.

For neutral closed-shell systems with integer occupations in a local linear electrolyte, an alternative path disables blockwise updates and employs line-search tangent trials within OT. Trial energies are estimated from the most recently accepted reaction field and cavity potential, followed by re-solving PB at the chosen step length to the specified tolerance. If the strictly evaluated total free energy exceeds the line-search origin by more than \(10^{- 9}\) Ha, the optimizer rolls back to the starting point and re-solves PB strictly on subsequent trial points, halving the step length if necessary. Whereas the archived late-SCF Newton trial operates on the PB solve at a fixed density, the tangent trial filters the orbital step length; both paths require electronic and PB tolerances to be met at the same density at convergence.

For the nonlocal nonlinear PB test in Appendix A, \texttt{PB\_CG\_TANGENT\_PROJECTION} projects the preconditioned gradient \(Pg\) in OT conjugate gradient using \(I-C_0 C_0^{\mathsf T}S_{\mathrm{AO}}\), where \(C_0\) contains the reference orbitals and \(S_{\mathrm{AO}}\) is the basis overlap matrix. This keeps the OT variable \(X\) in the tangent space \(C_0^{\mathsf T}S_{\mathrm{AO}}X=0\).

Whenever atomic forces are requested, the cavity is reconstructed at the converged electron density and the PB residual is driven strictly below the force tolerance prior to force evaluation; subsequent analyses accept only configurations with converged electronic and PB residuals and finite energies and forces. Salt-free local linear models without polarization smearing bypass this PB solver. Beyond joint electronic--reaction-field stationarity, reliable forces also require every term in the free-energy functional to possess continuous density derivatives, motivating our treatment of the cavity surface-energy singularity below.

\subsection{\texorpdfstring{\(C^{2}\) Smoothing and Continuous Variational Derivatives of the Cavity Surface Energy}{C\^{}\{2\} Smoothing and Continuous Variational Derivatives of the Cavity Surface Energy}}\label{c2-smoothing-and-continuous-variational-derivatives-of-the-cavity-surface-energy}

Varying the cavity surface energy \(\tau\int|\nabla S|\, d^{3}r\) introduces the unit surface normal \(\nabla S/|\nabla S|\). Where \(\nabla S\) vanishes, this normal is undefined, while applying a hard cutoff to small gradients creates a jump discontinuity near the threshold that contaminates both the electronic potential and nuclear forces. Defining \(s = |\nabla S|\) and \(x = s/\eta\), with \(S(n)\) for local cavities and \(S_{\mathrm{cav}}\) for nonlocal cavities, we replace the gradient norm inside a neighborhood of zero with a piecewise polynomial:

\begin{equation*}
f_{\eta}(s) = \begin{cases}
\eta(3x^{2} - 3x^{3} + x^{4}), & 0 \leq s < \eta, \\
s, & s \geq \eta,
\end{cases}
\quad\quad A_{\mathrm{cav}} = \tau\int f_{\eta}(|\nabla S|)\, d^{3}r,
\end{equation*}

We set the smoothing width to \(\eta = 5 \times 10^{-5}\) bohr\(^{-1}\). Within \(0 \le s < \eta\), the derivatives are \(f'_{\eta}(s) = 6x - 9x^{2} + 4x^{3}\) and \(f''_{\eta}(s) = (6/\eta)(1 - x)(1 - 2x)\). At the origin, \(f_{\eta}(0) = f'_{\eta}(0) = 0\) and \(f''_{\eta}(0) = 6/\eta\); at the matching point \(s = \eta\), the value and first two derivatives equal \(\eta\), 1, and 0, respectively, joining the outer linear branch with second-order continuity. Although \(f'_{\eta}\) reaches 1.25 at \(s = \eta/2\), this overshoot is confined strictly to the smoothing interval (Fig.~\ref{fig:1}b(ii)). The weighted surface normal \(f'_{\eta}(s)\nabla S/s\) therefore vanishes continuously as \(s \to 0\), and the variational derivative of the cavity surface energy with respect to \(S\) equals the divergence of this weighted normal multiplied by \(-\tau\). Total energies, electronic potentials, and analytic forces thus derive from a single smooth functional; its impact on mirror-symmetric SCF convergence is evaluated in Sec.~3.2, whereas sensitivity to \(\eta\) and finite-difference accuracy of the smoothed area force remain untested here. Having established coupled convergence and smooth derivatives for fixed-charge systems, we now introduce the electrode-potential reference for periodic constant-potential simulations.

\subsection{Dual-Window Electrode-Potential Referencing in Vacuum-Free Periodic Cells}\label{dual-window-electrode-potential-referencing-in-vacuum-free-periodic-cells}

In a vacuum-free periodic slab cell filled entirely with continuum electrolyte, the electron electrostatic potential energy is first planar-averaged parallel to the electrode surface to obtain the slab-normal profile \(V(z)\) (i.e., the transverse-plane average of the electron potential energy). We define a dual-window reference as the equal-weight average of \(V(z)\) over two spatial sampling intervals inside the electrolyte (which may adjoin across the periodic cell boundary, as in Sec.~3.3): integrating along \(z\) yields the left and right interval means \(\bar{V}_{L}\) and \(\bar{V}_{R}\), the reference potential energy \(V_{\mathrm{win}} = (\bar{V}_{L} + \bar{V}_{R})/2\), and the potential descriptor \(W(N) = V_{\mathrm{win}} - \mu_{\mathrm{KS}}(N)\) (reported in eV; relating this quantity to a voltage relative to the standard hydrogen electrode requires an additional scale calibration, distinct from a vacuum work function referenced to a vacuum level). Three quality criteria are enforced simultaneously: the potential-energy span within each sampling interval must not exceed 2 meV, the absolute difference between the two interval means must not exceed 2 meV, and the minimum ion-shape value in each interval must be at least 0.99. The first two criteria diagnose local flatness and sensitivity to sampling position or asymmetry between the intervals, while the third excludes ion-inaccessible interfacial regions; importantly, these checks certify a well-defined, reproducible intra-cell reference without constraining any uniform shift of both intervals relative to the model bulk-electrolyte reference, thereby exposing finite-cell offsets for separate quantification in Sec.~3.3.

\begin{figure}[htbp]
\centering
\includegraphics[width=\linewidth]{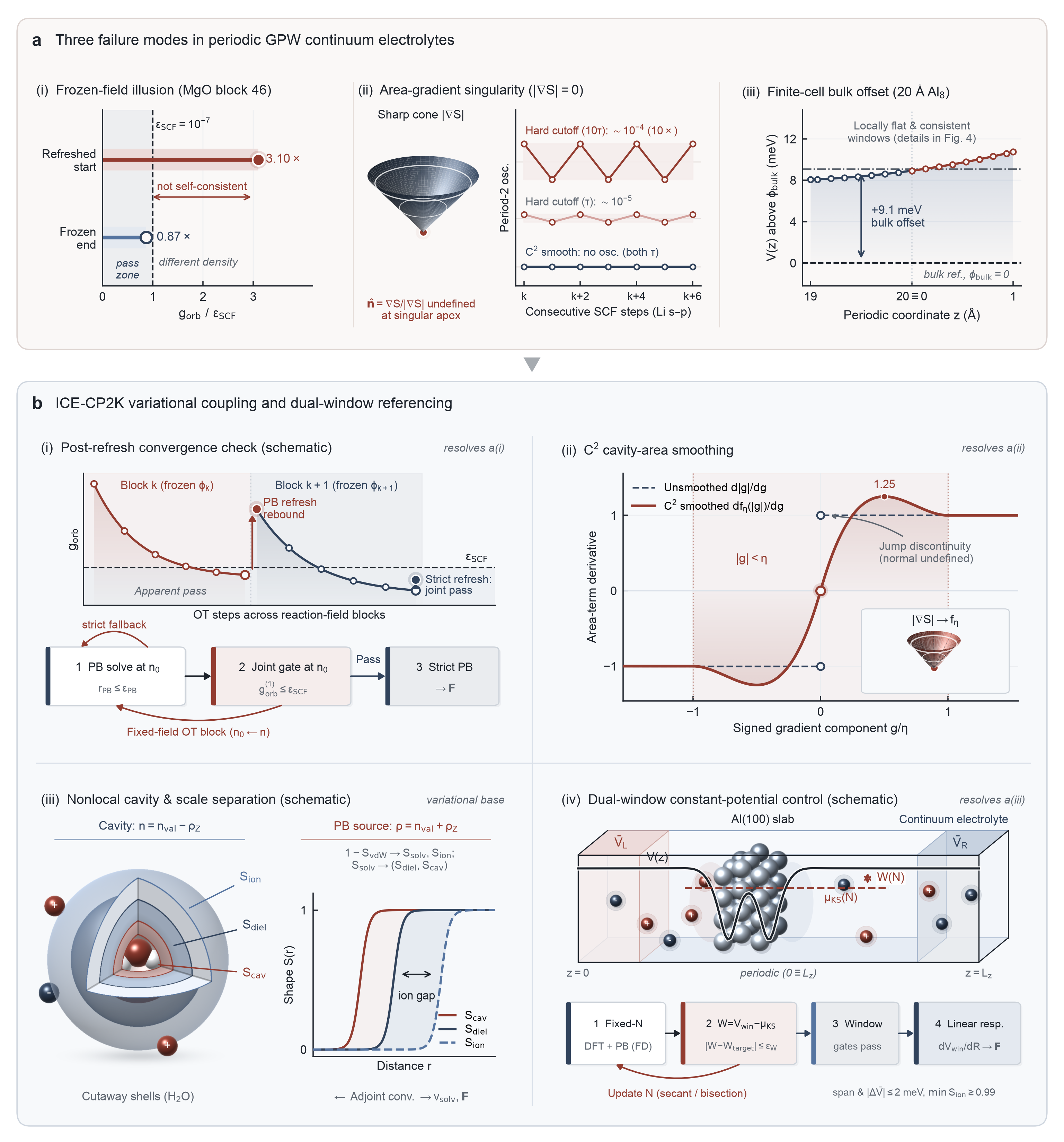}
\caption{Failure modes and ICE-CP2K variational architecture in periodic GPW continuum electrolytes. (a) Three numerical and physical pitfalls: (i) frozen-field orbital-gradient illusion in the final (46th) update block of clean MgO(100), where the block-end value drops to \(0.87\,\varepsilon_{\mathrm{SCF}}\) at a different density despite the post-refresh start lying at \(3.10\,\varepsilon_{\mathrm{SCF}}\); (ii) nondifferentiable cavity-area apex at \(|\nabla S|=0\) driving period-two Li \(s\)--\(p\) oscillations under a hard gradient cutoff (scaling \(\sim 10\times\) from \(\tau\) to \(10\tau\)), eliminated by \(C^{2}\) smoothing; (iii) uniform \(+9.1\)~meV finite-cell bulk offset across locally flat periodic cell-edge windows in 20~\AA{} Al\textsubscript{8}(100) (calculated profile; see Fig.~\ref{fig:4} for window diagnostics). (b) Corresponding ICE-CP2K formulation: (i) schematic post-refresh convergence check evaluating the PB residual and first orbital gradient at the same density; (ii) piecewise \(C^{2}\) smoothing of the area derivative \(df_{\eta}/dg\) over \(|g|<\eta\) (peak \(1.25\)); (iii) schematic two-stage nonlocal cavity separating \(S_{\mathrm{cav}}\), \(S_{\mathrm{diel}}\), and \(S_{\mathrm{ion}}\) with adjoint-convolution derivatives; (iv) schematic dual-window constant-potential control coupling fixed-\(N\) DFT+PB, safeguarded \(N\) updates, window-quality gates, and linear-response reference-potential force corrections (\(\mathrm{d}V_{\mathrm{win}}/\mathrm{d}R\to\mathbf{F}\)).}\label{fig:1}
\end{figure}

Under dual-window constant-potential control, the inner loop holds \(N\) fixed with Fermi--Dirac occupations (via diagonalization or fractional-occupation orbital transformation), and the outer loop updates \(N\) via a safeguarded secant method with automatic bisection fallback (Fig.~\ref{fig:1}b(iv)). Only states converged in both electronic structure and PB residual participate in outer updates, using the smaller of the prescribed chemical-potential tolerance and 2 meV as the root-finding criterion (Appendix A). The final energy and requested forces are accepted only when both the target residual and all three window-quality criteria are satisfied. Restarts recover the accepted fractional electron number and, for compatible dielectric models, the saved PB potential field.

For the constant-potential tests with zero input cell charge (\texttt{CHARGE 0}), let \(\Delta N = N - N_{\mathrm{core}}\), where \(N_{\mathrm{core}}\) is the total valence electron count of the ionic cores (the general charged-cell convention is noted in Appendix D). At fixed reservoir chemical potential \(\mu = \mu_{\mathrm{SHE}} - eU_{\mathrm{SHE}}\), stationarity of the bulk-referenced grand potential \(\Omega_{0} = A - \mu\Delta N\) with respect to \(N\) gives \(\mu_{\mathrm{KS}} = \mu\). In the finite cell, however, the dual-window reference \(V_{\mathrm{win}}\) depends on both \(N\) and the atomic coordinates; we therefore distinguish two manuscript-defined bookkeeping energies---the bulk-referenced grand potential \(\Omega_{0}\) and the window-aligned energy:

\[\Omega_{0} = A - (\phi_{\mathrm{bulk}} - W_{\mathrm{target}})\Delta N,\quad\quad\Omega_{\mathrm{win}} = A - (V_{\mathrm{win}} - W_{\mathrm{target}})\Delta N.\]

With the model bulk-electrolyte reference \(\phi_{\mathrm{bulk}} = 0\), the target \(W_{\mathrm{target}}\) corresponds to the reservoir chemical potential \(\mu = -W_{\mathrm{target}}\), so the two expressions for \(\Omega_{0}\) are identical: \(\Omega_{0} = A - \mu\Delta N = A + W_{\mathrm{target}}\Delta N\). For the finite-cell dual-window calculation, we do not solve for a stationary point at fixed reservoir chemical potential; instead, we solve the root condition \(V_{\mathrm{win}}(N) - \mu_{\mathrm{KS}}(N) = W_{\mathrm{target}}\). At fixed geometry with electronic and PB self-consistency (\(\partial A/\partial N = \mu_{\mathrm{KS}}\)), this root yields \(\partial_{N}\Omega_{0} = V_{\mathrm{win}} - \phi_{\mathrm{bulk}}\) and \(\partial_{N}\Omega_{\mathrm{win}} = -\Delta N\partial_{N}V_{\mathrm{win}}\), neither of which vanishes in general; satisfying the target \(W_{\mathrm{target}}\) therefore does not imply stationarity of \(\Omega_{\mathrm{win}}\) with respect to \(N\). Constant-potential forces along a nuclear coordinate \(R\) are instead defined as the negative total derivative of \(\Omega_{\mathrm{win}}\) along the sequence of geometries reconverged to the same target \(W_{\mathrm{target}}\):
\[
F = F_N + \Delta N\,\frac{dV_{\mathrm{win}}}{dR}
  + (W - W_{\mathrm{target}})\,\frac{dN^*}{dR},
\qquad F_N = -\left(\frac{\partial A}{\partial R}\right)_N ,
\]
where the final term accounts for a finite target root residual and the reference-potential response is
\[
\frac{dV_{\mathrm{win}}}{dR}
= \left(\frac{\partial V_{\mathrm{win}}}{\partial R}\right)_N
 + \left(\frac{\partial V_{\mathrm{win}}}{\partial N}\right)_R \frac{dN^*}{dR}.
\]
In the present implementation, we linearize the coupled electronic and PB equations about the converged state and solve the resulting linear-response system in Krylov space, enforcing \(d(V_{\mathrm{win}}-\mu_{\mathrm{KS}})/dR = 0\) to obtain \(dN^*/dR\) and \(dV_{\mathrm{win}}/dR\) analytically without additional displaced-geometry SCF solves. This full-force implementation supports local PB and spin-restricted GPW with Fermi--Dirac occupations (Appendix D). Section~3.1 tests the fixed-\(N\) partial force \(F_N\) via Al finite differences, while Sec.~3.3 directly probes the full constant-potential force along reconverged fixed-\(W_{\mathrm{target}}\) displacements of \(\Omega_{\mathrm{win}}\).

\section{Results}\label{results}

\subsection{Model Benchmarks and Electronic--Electrolyte Coupling Consistency}\label{model-benchmarks-and-electronicelectrolyte-coupling-consistency}

\begin{figure}[htbp]
\centering
\includegraphics[width=\linewidth]{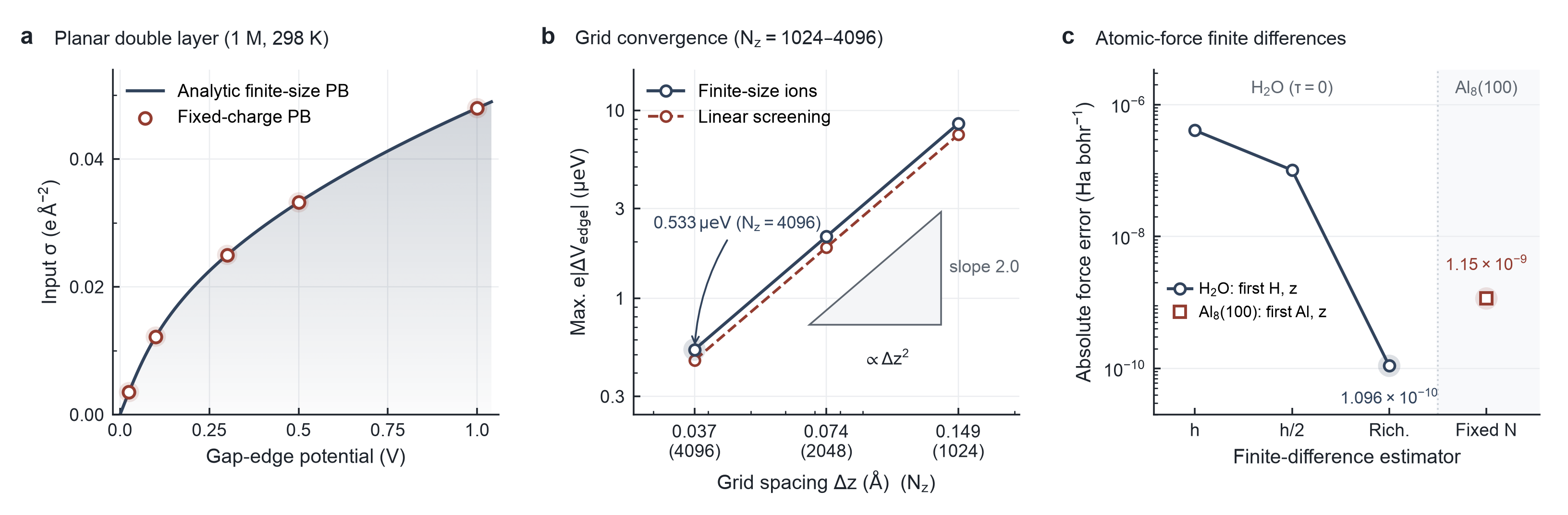}
\caption{(a) Planar electric double layer with finite-size ions at 1 M and 298 K. Each circle marks a fixed-surface-charge PB solve: the vertical axis shows the prescribed single-face surface charge density, the horizontal axis gives the solved potential at the ion-free gap edge, and the solid curve shows the analytic charge--potential relation. The 0.1 M point-ion Gouy--Chapman test is summarized in Table~\ref{tab:1}. (b) Maximum grid error at each grid spacing (\(N_z=1024, 2048, 4096\)) for both ionic models expressed as the potential-energy error \(e|\Delta V_{\mathrm{edge}}|\) for a \(+ e\) probe charge. (c) Absolute differences between finite-difference and analytic forces: five-point Richardson check for the \(z\)-component force on the first H atom (atom 2 in O--H--H ordering) of H\textsubscript{2}O using step sizes \(h = 0.001\) bohr and \(h/2\) at \(\tau = 0\), together with a separate five-point check (steps 0.001 and 0.0005 bohr) for the \(z\)-component force on the first Al atom in Al\textsubscript{8}(100) at fixed \(N\) (open square).}\label{fig:2}
\end{figure}

We organize validation across separate model combinations from foundational electrostatic checks to coupled calculations: standalone PB benchmarks, molecular solvation-energy consistency, orbital--reaction-field coupling criteria, analytic nuclear forces, and metallic-surface convergence. First, testing the PB solver on prescribed solute charges isolates electrostatic discretization errors from electronic self-consistency. In a 1 M planar electric double layer, the finite-size PB solution reproduces the analytic charge--potential curve and both linear screening and finite-size ions exhibit clean second-order grid convergence (Figs.~\ref{fig:2}a and 2b); the 0.1 M, 0.2 V point-ion numerical solution agrees closely with the analytic Gouy--Chapman relation \cite{grahame1947}; and the cell-integrated net ionic charge around a charged graphene sheet compensates the prescribed source charge. Table~\ref{tab:1} also reports the radial quadrature error for a sharp-interface Born sphere of radius 1 \AA{}, verifying numerical quadrature accuracy independent of periodic-image and diffuse-boundary effects.

{\small\setlength{\tabcolsep}{4pt}
\begin{longtable}[]{@{}
  >{\raggedright\arraybackslash}p{(\linewidth - 4\tabcolsep) * \real{0.3000}}
  >{\raggedright\arraybackslash}p{(\linewidth - 4\tabcolsep) * \real{0.4300}}
  >{\raggedleft\arraybackslash}p{(\linewidth - 4\tabcolsep) * \real{0.2700}}@{}}
\caption{Independent verification of analytic electrostatic limits, internal variational consistency, and cross-code molecular solvation energies.}\label{tab:1}\\
\toprule\noalign{}
\begin{minipage}[b]{\linewidth}\raggedright
\textbf{Category and System}
\end{minipage} & \begin{minipage}[b]{\linewidth}\raggedright
\textbf{Metric}
\end{minipage} & \begin{minipage}[b]{\linewidth}\raggedleft
\textbf{Result}
\end{minipage} \\
\midrule\noalign{}
\endfirsthead
\toprule\noalign{}
\begin{minipage}[b]{\linewidth}\raggedright
\textbf{Category and System}
\end{minipage} & \begin{minipage}[b]{\linewidth}\raggedright
\textbf{Metric}
\end{minipage} & \begin{minipage}[b]{\linewidth}\raggedleft
\textbf{Result}
\end{minipage} \\
\midrule\noalign{}
\endhead
\bottomrule\noalign{}
\endlastfoot
Analytic limit: planar PB, 1 M, linear and finite-size ions & Observed grid-convergence order; max \(e|\Delta V_{\mathrm{edge}}|\) at \(N_{z} = 4096\) (for a +e probe charge) & 1.992--2.000; 0.533 \ensuremath{\mu}eV \\
Analytic limit: planar PB, 0.1 M point ions, 0.2 V & Maximum relative error vs. Gouy--Chapman relation & \(8.65 \times 10^{- 4}\) \\
Internal consistency: graphene, prescribed \(+ 2e\) source, 1 M linear screening & Cell-integrated physical net ionic charge & \(- 1.9999999999\, e\) \\
Analytic quadrature: sharp-interface Born sphere, radius 1 \AA{} & Absolute error of radial numerical quadrature vs. analytic energy & \(2.13 \times 10^{- 8}\) Ha \\
Internal consistency: H\textsubscript{2}O, matched linear-response PB limit & Nonlinear vs. linear energy difference; max force-component difference & \(9.77 \times 10^{- 13}\) Ha; \(2.04 \times 10^{- 11}\) Ha/bohr \\
Cross-code comparison: 16 \AA{} cell, five neutral molecules; separate H\textsubscript{2}O & Mean absolute solvation-energy difference vs. JDFTx; H\textsubscript{2}O absolute difference & 3.851; 3.006 meV \\
Internal consistency: H\textsubscript{2}O (\(\lambda_{D} = 3\) \AA{}) and Al\(_{8}\)(100) (fixed \(N\)) & Five-point finite-difference vs. analytic \(z\)-force error & \(1.096 \times 10^{- 10}\); \(1.15 \times 10^{- 9}\) Ha/bohr \\
\end{longtable}
}

\begin{figure}[htbp]
\centering
\includegraphics[width=0.90\linewidth]{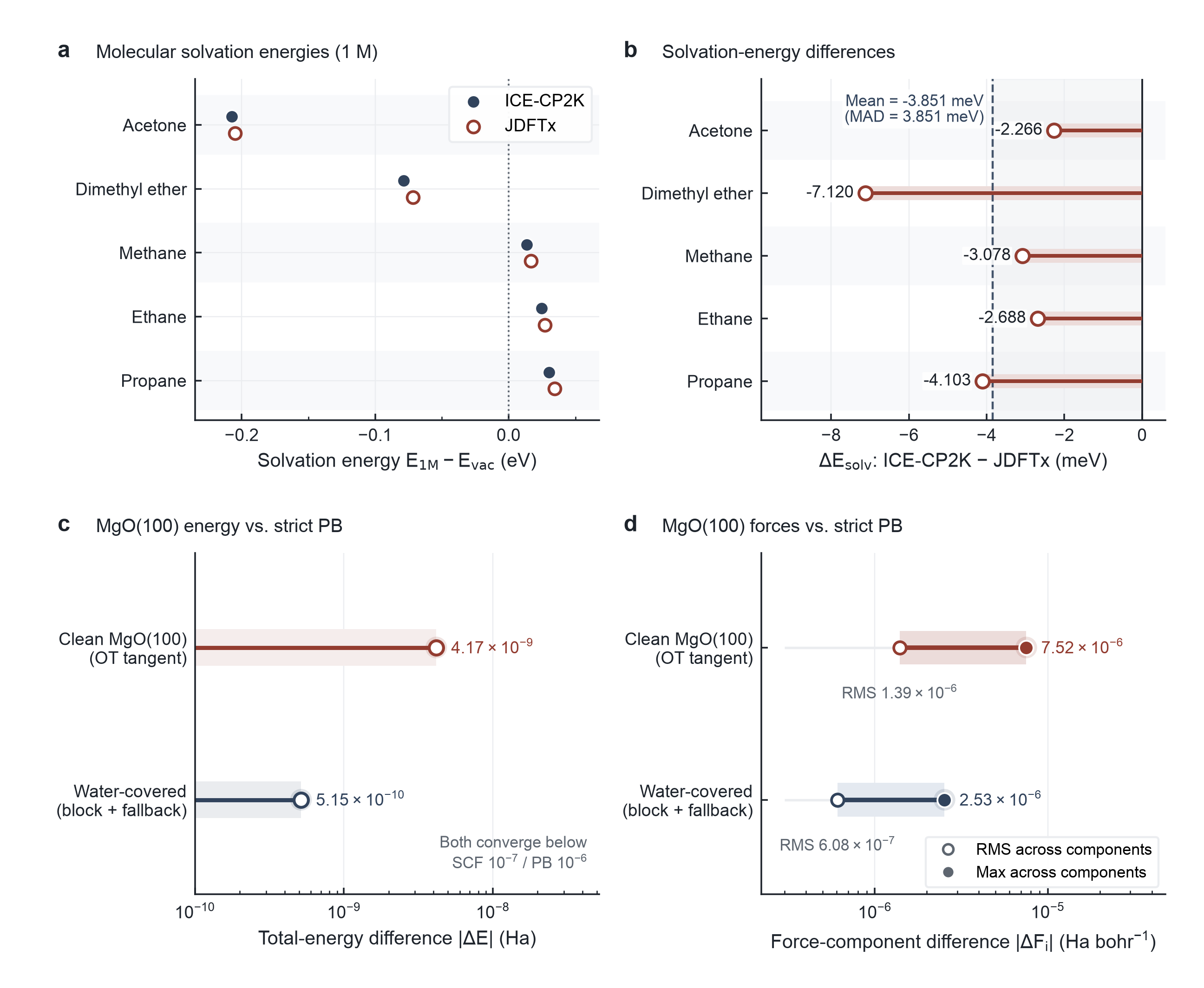}
\caption{(a, b) Fixed-geometry solvation energies (1 M electrolyte minus vacuum) of five neutral molecules in a 16 \AA{} cubic cell and signed differences (ICE-CP2K minus JDFTx). ICE-CP2K used nonzero surface tension with the unsmoothed area term; the five-molecule signed mean difference is \ensuremath{-}3.851 meV (mean absolute difference 3.851 meV; a separate H\textsubscript{2}O benchmark is excluded). (c, d) Absolute total-energy differences and RMS and maximum atomic-force-component differences comparing different solver paths within ICE-CP2K on MgO(100) slabs. The clean slab (OT tangent trials) is compared against a saved every-evaluation strict PB reference; the water-covered slab (blockwise updates paired with the archived late-SCF finite-step Newton trial) is compared against a paired every-evaluation strict PB run in the same job, with all 42 late-SCF trials falling back to strict PB solves.}\label{fig:3}
\end{figure}

Building on these electrostatic benchmarks, we verify coupled electronic--electrolyte energetics on neutral molecules. At fixed molecular geometries, the solvation energy is defined as the electronic energy difference between 1 M electrolyte and vacuum, \(\Delta E_{\mathrm{solv}} = E_{1\, M} - E_{\mathrm{vac}}\). Figures~\ref{fig:3}a and 3b compare ICE-CP2K against JDFTx LinearPCM using identical frozen geometries, cell dimensions, and nominal 1 M salt concentration, while each code retains its own basis set, pseudopotentials, and cavity definition \cite{gunceler2013,sundararaman2017jdftx}: signed differences across five neutral molecules range from \ensuremath{-}7.120 to \ensuremath{-}2.266 meV with a mean absolute difference of 3.851 meV, while a separate H\textsubscript{2}O benchmark differs by 3.006 meV (excluded from the five-molecule average). Because basis sets, pseudopotentials, and cavity-defining densities differ between the two codes, these differences are not decomposed into individual contributions.

Turning to the first coupling issue, we first illustrate why electronic convergence must be assessed after re-solving PB at the current density rather than at the end of a frozen block. In a clean MgO(100) run that kept the reaction field frozen within each update block and reported outer-SCF nonconvergence, the first orbital gradient immediately after re-solving PB at the start of the final (46th) block was \(3.1 \times 10^{-7}\), above the \(10^{-7}\) threshold, whereas the outer RMS gradient at the end of the frozen-field block dropped to \(8.7 \times 10^{-8}\) at a different electron density (Fig.~\ref{fig:1}a(i)). With \texttt{OUTER\_SCF TYPE NONE}, the outer loop copies the inner OT convergence measure directly, so both readings use the exact same preconditioned RMS orbital-gradient norm (Sec.~2.2). Although the frozen block-end reading lay below threshold, the electrons and electrolyte had not achieved self-consistency when the outer loop terminated; introducing late-SCF PB trials with strict fallback allowed the same slab to satisfy both tolerances.

We next verify that the post-refresh convergence criterion reproduces the endpoint obtained when PB is solved strictly at every electronic evaluation on MgO(100) slabs in a 1 M local linear electrolyte (Figs.~\ref{fig:3}c and 3d). For the 96-atom clean slab using safeguarded OT tangent trials with step-length correction (blockwise updates disabled), both calculations met the electronic and PB tolerances, with endpoint differences of \(4.17 \times 10^{- 9}\) Ha in total energy and \(7.52 \times 10^{- 6}\) (maximum) and \(1.39 \times 10^{- 6}\) (RMS) Ha/bohr across all 288 Cartesian force components. For the 102-atom water-covered slab using blockwise updates paired with the archived finite-step Newton trial late in the SCF iteration, all 42 trials failed the acceptance check and automatically fell back to re-solving PB at the current density to the specified tolerance; relative to the paired every-evaluation strict PB run, both calculations met the electronic and PB tolerances with endpoint differences of \(5.15 \times 10^{- 10}\) Ha in energy and 6.08\ensuremath{\times}10\textsuperscript{\ensuremath{-}7} (RMS) and \(2.53 \times 10^{- 6}\) (maximum) Ha/bohr in atomic forces. This confirms that fallback recovers the strict reference endpoint within the differences reported in Fig.~\ref{fig:3}, though the water-covered slab test alone does not demonstrate acceptance of limited-step Newton trials or isolate the standalone blockwise switch.

We next examine analytic atomic forces and convergence on an extended metallic surface. Displacing the first H atom of H\textsubscript{2}O along \(z\) in an electrolyte with \(\lambda_{D} = 3\) \AA{}, the analytic force agrees with the negative Richardson-extrapolated free-energy derivative to \(1.096 \times 10^{- 10}\) Ha/bohr; displacing the first Al atom along \(z\) in Al\(_{8}\)(100) while holding the electron number fixed at its central-geometry value, the negative derivative of \(\Omega_{0}\) matches the fixed-\(N\) analytic force to \(1.15 \times 10^{- 9}\) Ha/bohr (Fig.~\ref{fig:2}c). On a larger metallic surface, a neutral 64-atom Pt(111) slab in 1 M electrolyte converges cleanly at fixed charge to an electronic residual of \(4.0 \times 10^{- 7}\) and a pre-force strict PB residual of \(8.66 \times 10^{- 7}\) Ha.

\subsection{Effect of Cavity-Area Smoothing on Self-Consistent Convergence}\label{effect-of-cavity-area-smoothing-on-self-consistent-convergence}

To examine the zero-gradient nondifferentiability of the cavity-area term, we test a mirror-symmetric Li system. With a hard gradient cutoff, the \(s\)--\(p\) density-matrix elements alternate between consecutive SCF steps in a period-two oscillation of amplitude $\sim 10^{-5}$, preventing convergence of the force-stage density-consistency check; increasing the effective surface tension tenfold amplifies the oscillation amplitude by approximately a factor of ten, whereas setting the surface tension to zero or displacing the Li atom off the cell mirror plane to (2.7, 2.8, 5.1) \AA{} eliminates the oscillation even without smoothing. Replacing the area integrand with the piecewise smooth form of Sec. 2.3 eliminates the period-two oscillation at both surface tensions (Fig.~\ref{fig:1}a(ii)), and all six force-stage SCF and density-consistency checks (atomic-guess and restart runs across 1, 2, and 4 MPI ranks) pass under each condition. Together, the linear scaling with surface tension and the off-mirror-plane control confirm that the instability originates from the discontinuous area derivative near zero gradient rather than unrelated numerical noise.

In an independent 8 \AA{} cubic H\textsubscript{2}O cell, replacing the unsmoothed area integrand with the smooth form shifts the total energy by only \(-4.47 \times 10^{-9}\) Ha. Note that the H\textsubscript{2}O finite-difference force benchmark in Sec.~3.1 sets \(\tau = 0\), testing the coupled electronic--PB force without surface tension and therefore not measuring area-term force errors; likewise, the six Li tests assess SCF and density consistency at the force-evaluation stage, whereas independent finite-difference accuracy of the smoothed area derivative remains to be tested.

\subsection{Dual-Window Electrode-Potential Referencing in Finite Periodic Cells}\label{dual-window-electrode-potential-referencing-in-finite-periodic-cells}

To evaluate electrode-potential referencing in vacuum-free periodic cells, we present Al(100) tests covering direct chemical-potential control, dual-window cold start and restart, cross-code comparison on common interior intervals, automatic state recovery, and constant-potential atomic displacements.

First, fixed-chemical-potential control referenced directly to the model bulk-electrolyte reference (\(\mu = - 4.50\) eV) was tested on an Al\(_{8}\)(100) slab in a 17 \AA{} cell without liquid sampling intervals. Starting from neutral atoms, four electron-number updates converged to \(N = 24.29045036\), matching the target chemical potential to within \(1.9 \times 10^{- 6}\) eV.

\begin{figure}[htbp]
\centering
\includegraphics[width=\linewidth]{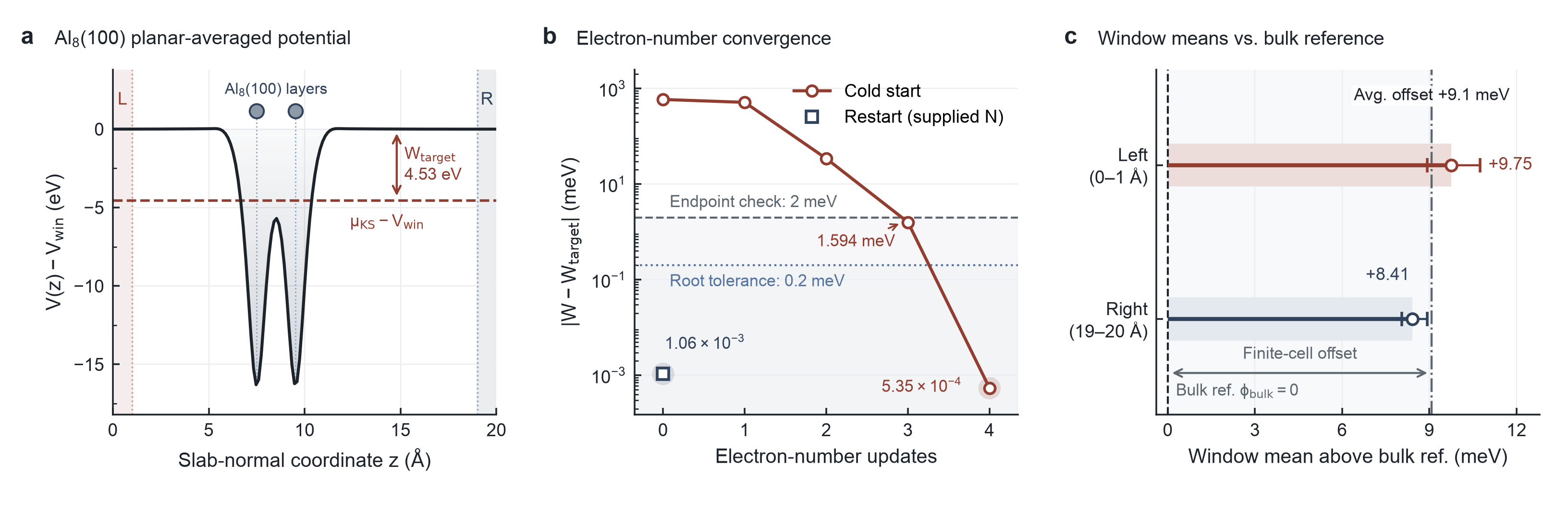}
\caption{(a) Planar-averaged electron electrostatic potential energy of the 20 \AA{} Al\(_{8}\)(100) cell shifted by the equal-weight dual-window mean \(V_{\mathrm{win}}\), with the two Al layers marked at \(z = 7.500\) and \(9.525\) \AA{} (the zoomed periodic cell-edge window profile is shown in Fig.~\ref{fig:1}a(iii)). (b) Absolute target residuals during cold-start electron-number updates (circles) and an independent restart supplied explicitly with the converged cold-start electron count (open square); dashed and dotted horizontal lines mark the external endpoint tolerance (2 meV) and the explicitly set internal root tolerance (EPS\_\allowbreak{}MU = 0.2 meV; default 2 meV), respectively. (c) Left and right sampling-interval means relative to the model bulk-electrolyte reference (+9.75 and +8.41 meV; error bars span the exact interval minimum-to-maximum range), which differ by 1.336 meV yet average to about \(+ 9.1\) meV above the bulk-electrolyte reference.}\label{fig:4}
\end{figure}

Next, the same slab was run in a \(5.72756493 \times 5.72756493 \times 20.0\) \AA{} cell with the dual-window reference: the two Al layers lie at \(z = 7.500\) and \(9.525\) \AA{} (slab midpoint \(8.5125\) \AA{}, periodic electrolyte midpoint \(18.5125\) \AA{}), and the native cell-edge sampling intervals occupy the first and last 1 \AA{} of the cell (\(z = 0\)--1 \AA{} and 19--20 \AA{}), meeting across the periodic cell boundary (Fig.~\ref{fig:4}a). We set \(W_{\mathrm{target}} = 4.52887768\) eV, a common cross-code benchmark value chosen from the reference chemical potential of that comparison (conversion to the standard hydrogen electrode scale requires a separate calibration), and explicitly tightened the internal root tolerance \texttt{EPS\_MU} to 0.2 meV rather than its 2 meV default. After the third electron-number update of the cold start, the residual dropped to 1.594 meV---below the 2 meV external endpoint tolerance (and default EPS\_\allowbreak{}MU) but still above the 0.2 meV internal root tolerance---and converged on the fourth update to \(W - W_{\mathrm{target}} = + 0.000535\) meV (Fig.~\ref{fig:4}b). A restart supplied explicitly with the cold-start electron count \(N = 24.28249462\), wave function, and PB field satisfied all criteria with zero electron-number updates. The left and right interval spans were 1.834 and 0.862 meV, with an inter-window mean difference of 1.336 meV (all below 2 meV) and minimum ion accessibility of 1.000 in both intervals (evaluated natively by taking the minimum over each transverse grid plane before taking the interval minimum). Nevertheless, the mean electron electrostatic potential energies in the two sampling intervals lay +9.75 and +8.41 meV above the model bulk-electrolyte reference (an average offset of about +9.1 meV; Figs.~\ref{fig:1}a(iii) and \ref{fig:4}c), consistent with diffuse-layer overlap in a 20 \AA{} cell and showing that local intra-cell flatness and agreement do not establish the infinite-bulk reference.

For cross-code comparison, a separate independent cold start was paired with JDFTx using a preselected pair of common interior sampling intervals flanking the electrolyte midpoint (17.5125--18.5125 \AA{} and 18.5125--19.5125 \AA{}). The latter interval overlaps the right cell-edge window by 0.5125 \AA{}. The window differences probe sensitivity to sampling position and asymmetry. The effect of rigid slab translation on \(V_{\mathrm{win}}\) and the total force remains unquantified. ICE-CP2K solved for the electron number using its native cell-edge windows, and an external verification script then integrated both codes' saved potential profiles over the identical interior intervals (evaluating ion accessibility via transverse-plane averages before taking the interval minimum). The resulting signed endpoint deviations \(W - W_{\mathrm{target}}\) relative to the target were \ensuremath{-}1.003 meV for ICE-CP2K and \ensuremath{-}1.172 meV for JDFTx, both within the 2 meV external tolerance (Table~\ref{tab:2}). These values measure each code's signed endpoint deviation on a shared spatial reference and are distinct from the absolute edge-window root-finding residuals plotted in Fig.~\ref{fig:4}b.

\begin{table}[tbp]
\centering\small\setlength{\tabcolsep}{4pt}
\caption{Cell-edge window diagnostics for 20 \AA{} Al\(_{8}\)(100), cross-code endpoint deviations on common interior intervals, and fixed-target-potential force and relaxation checks.}\label{tab:2}
\begin{tabular}{@{}
  >{\raggedright\arraybackslash}p{(\linewidth - 4\tabcolsep) * \real{0.3399}}
  >{\raggedright\arraybackslash}p{(\linewidth - 4\tabcolsep) * \real{0.3800}}
  >{\raggedleft\arraybackslash}p{(\linewidth - 4\tabcolsep) * \real{0.2800}}@{}}
\toprule\noalign{}
\begin{minipage}[b]{\linewidth}\raggedright
\textbf{Benchmark and Reference Setup}
\end{minipage} & \begin{minipage}[b]{\linewidth}\raggedright
\textbf{Metric}
\end{minipage} & \begin{minipage}[b]{\linewidth}\raggedleft
\textbf{Result}
\end{minipage} \\
\midrule\noalign{}
Cell-edge intervals, ICE-CP2K cold start & Intra-window potential-energy spans (left / right) & 1.834 / 0.862 meV \\
Same as above & Interval means relative to bulk-electrolyte reference (left / right) & +9.75 / +8.41 meV (avg. +9.1 meV) \\
Same as above & Absolute inter-window mean difference; native \(\min S_{\mathrm{ion}}\) (left / right) & 1.336 meV; 1.000 / 1.000 \\
Same as above & Signed \(W - W_{\mathrm{target}}\) (explicit EPS\_\allowbreak{}MU = 0.2 meV) & +0.000535 meV \\
Cell-edge intervals, restart with explicit \(N\) & Signed \(W - W_{\mathrm{target}}\); electron-number updates & \ensuremath{-}0.001064 meV; 0 \\
Common interior intervals, independent cold starts & Signed \(W - W_{\mathrm{target}}\) relative to target (ICE-CP2K / JDFTx) & \ensuremath{-}1.003 / \ensuremath{-}1.172 meV \\
Fixed target \(W_{\mathrm{target}}\), first Al atom, \(z\) & Central-difference forces (\(h=0.02\) / \(0.01\) bohr) & \(\begin{aligned}3.00139338\times10^{-3}\\ 3.00279476\times10^{-3}\end{aligned}\)~Ha/bohr \\[3pt]
Same displacement test & Central differences minus full analytic force (coarse / fine) & \(\begin{aligned}-1.85\times10^{-6}\\ -4.49\times10^{-7}\end{aligned}\)~Ha/bohr \\[3pt]
Same displacement test & Richardson force minus full / fixed-\(N\) analytic force & \(+1.8\times10^{-8}\) / \(\sim -1.26\times10^{-6}\)~Ha/bohr \\[3pt]
Same displacement test & Fixed-\(N\) force / window correction / full force (approx.) & \(\begin{aligned}3.00452\times10^{-3}\\ -1.28\times10^{-6}\\ 3.00324\times10^{-3}\end{aligned}\)~Ha/bohr \\[3pt]
Same displacement test & Finite root residual term (magnitude at the \(10^{-6}\) eV tolerance, estimated using the measured response) & \(\lesssim 1.2\times10^{-10}\)~Ha/bohr \\[2pt]
Fixed cell, fixed target \(W_{\mathrm{target}}\), BFGS relaxation (Al\textsubscript{8}) & Convergence step (geometries); final pre-force PB residual; potential residual & Step 4 (5 geometries); \(4.8213\times10^{-9}\) Ha; \(8.1719\times10^{-7}\) eV \\
\bottomrule
\end{tabular}
\end{table}

Automatic state recovery without manual intervention was verified in an independent restart that read \(N = 24.28249649\) directly from the saved state file with no input electron-number override. Relative to its own cold start, the bulk-referenced grand potential \(\Omega_{0}\) agreed to \(2.83 \times 10^{- 12}\) Ha and the largest fixed-\(N\) force-component difference was \(2.96 \times 10^{- 7}\) Ha/bohr. Unlike the explicit-\(N\) restart plotted in Fig.~\ref{fig:4}b, this test verifies autonomous reproduction of both fractional electron count and reaction-field state.

Finally, we directly probed the window-response contribution under atomic displacements at fixed target \(W_{\mathrm{target}}\) (Table~\ref{tab:2}). Displacing the first Al atom along \(z\), reconverging \(N\) and PB independently at each displaced geometry, and taking central differences (\(-d\Omega_{\mathrm{win}}/dz\)) at step sizes of \(h = 0.02\) and \(0.01\) bohr yielded differences from the full window-corrected analytic \(z\)-force of \(-1.85 \times 10^{-6}\) and \(-4.49 \times 10^{-7}\) Ha/bohr, respectively. Their ratio of 4.12 is consistent with the \(O(h^{2})\) truncation error of the central difference, and two-point Richardson extrapolation \([4F_{\mathrm{CD}}(0.01)-F_{\mathrm{CD}}(0.02)]/3\) reduces the discrepancy against the full analytic force to \(+1.8 \times 10^{-8}\) Ha/bohr (compared with \(\sim -1.26 \times 10^{-6}\) Ha/bohr if the window-response correction is omitted). From the fine displacement, \(dN^{*}/dz = 3.27549 \times 10^{-3}\) electrons/bohr and \(dV_{\mathrm{win}}/dz = -4.53133 \times 10^{-6}\) Ha/bohr agree with the analytic linear-response values to 0.70\% and 0.12\%, respectively; with \(\Delta N \simeq 0.2825\) electrons, the window-response correction is \(\sim -1.28 \times 10^{-6}\) Ha/bohr, while the measured \(dN^{*}/dz\) bounds the finite root residual term at the \(10^{-6}\) eV tolerance to \(\lesssim 1.2 \times 10^{-10}\) Ha/bohr.

In a separate fixed-cell BFGS relaxation of the Al\textsubscript{8} slab at fixed \(W_{\mathrm{target}}\) using all 24 full analytic force components and \(\Omega_{\mathrm{win}}\), convergence was achieved at geometry step 4 (five geometries), with a final pre-force PB residual of \(4.8213 \times 10^{-9}\) Ha and a target-potential deviation of \(8.1719 \times 10^{-7}\) eV (below the \(10^{-6}\) eV input tolerance; at the displacement-test response scale, this deviation corresponds to \(\sim 1.0 \times 10^{-10}\) Ha/bohr). This confirms reliable transfer of jointly converged full forces and aligned energies to the optimizer.

\section{Discussion}\label{discussion}

With respect to scope, the inner electronic--PB problem is variational at fixed \(N\), whereas constant-potential control imposes a distinct outer root condition on \(N\): gapped fixed-\(N\) systems with integer occupations can be minimized directly via integer-occupation OT, while constant-potential electrodes use fractional occupations so that the electron count can vary continuously with target potential (evaluated via diagonalization for the Al slab benchmarks here). The validation benchmarks probe distinct model combinations: the MgO slabs validate safeguarded OT tangent trials and fallback recovery for late-SCF Newton trials in local linear electrolytes, the H\textsubscript{2}O finite-difference force test covers nonlocal cavities, nonlinear dielectrics, and tangent-space projection at \(\tau = 0\), and the neutral Pt(111) slab confirms self-consistent fixed-charge convergence on an extended metal surface (without establishing a potential of zero charge or capacitance on its own). Switching occupation schemes, dielectric models, or solvers warrants verification for each target model combination (full coupling conditions and input constraints are summarized in Appendix D).

Placing our two numerical formulations in context, density-dependent cavities widely represent nonelectrostatic interfacial free energy via surface area \cite{andreussi2012}, while continuous surface-charge methods apply smoothing to suppress potential discontinuities arising from discretized cavity surfaces \cite{york1999,scalmani2010}; here we directly smooth the density-defined area integrand on the real-space GPW grid. Smoothing \(|\nabla S|\) directly ensures that total energies, electronic effective potentials, and analytic forces derive from one differentiable functional, shifting the total energy by \(-4.47 \times 10^{-9}\) Ha in the independent 8 \AA{} cubic H\textsubscript{2}O benchmark. The linear scaling of the mirror-plane Li oscillation amplitude with surface tension, together with its complete elimination upon smoothing, directly confirms the sensitivity of this instability to the area derivative. The Li tests establish SCF and density consistency at force evaluation, whereas independent finite-difference verification of the smoothed area force remains to be tested.

For potential referencing, existing grand-canonical implementations either reference to the bulk electrolyte potential \cite{letchworth2012,sundararaman2017gc} or control a local inner potential inside the electrode \cite{melander2024}. Defining a dual-window reference inside the electrolyte couples the reference definition directly to diagnostic checks of local flatness, sampling-position sensitivity, and ion accessibility evaluated from the electrostatic profile and ion-shape field. On the 20 \AA{} Al(100) slab, the 1.336 meV inter-window mean difference shows agreement between the two adjacent cell-edge intervals within the 2 meV tolerance, whereas their \(\sim +9.1\) meV shared offset above the model bulk-electrolyte reference is consistent with overlapping diffuse layers in a single finite cell. Interpreting a finite-cell window reference as an infinite-bulk electrode potential therefore requires increasing electrolyte thickness while re-checking all three window criteria at each cell height, and the effect of rigid slab translation on the reference and total force has not yet been quantified.

Finally, displacing atoms at fixed target potential changes both the equilibrium electron count and the dual-window reference potential energy: Sec.~3.1 verifies the fixed-\(N\) partial force via Al finite differences, while Sec.~3.3 verifies the surface-normal component at fixed \(W\) using central differences and Richardson extrapolation of \(\Omega_{\mathrm{win}}\) and demonstrates five-geometry fixed-cell BFGS relaxation with all 24 full analytic forces. Variable-cell relaxation additionally requires the full solvent stress tensor, and spin-unrestricted electrodes with unconstrained total spin-magnetization relaxation under constant potential require dedicated validation.

\section{Conclusions}\label{conclusions}

When variationally coupling a continuum electrolyte to Gaussian and plane wave DFT, confirming electronic--electrolyte self-consistency requires checking the first orbital gradient and PB residual at the same density after re-solving the PB equation to the specified tolerance: on 1 M clean MgO(100) (OT tangent trials) and water-covered MgO(100) (blockwise updates with all 42 archived late-SCF Newton trials falling back to strict solves), endpoint energies agree with every-evaluation strict PB references to \(4.17 \times 10^{-9}\) and \(5.15 \times 10^{-10}\) Ha, respectively, while for H\textsubscript{2}O at \(\tau = 0\), the analytic \(z\)-component force on hydrogen agrees with Richardson-extrapolated finite differences to \(1.096 \times 10^{-10}\) Ha/bohr. Piecewise \(C^{2}\) smoothing of the cavity-area integrand drives the weighted surface normal continuously to zero at vanishing gradients, completely eliminating the period-two SCF oscillation of mirror-symmetric Li across both tested surface tensions; in an independent 8 \AA{} cubic H\textsubscript{2}O cell, replacing the unsmoothed area integrand with the smooth form shifts the total energy by \(-4.47 \times 10^{-9}\) Ha. In the 20 \AA{} Al(100) cell, the two electrolyte sampling intervals pass the ion-accessibility and 2 meV flatness and inter-window agreement checks (mean difference 1.336 meV), yet their average lies about 9.1 meV above the model bulk-electrolyte reference, underscoring that local flatness must be complemented by thickness-convergence checks when relating finite-cell potentials to bulk references; the window-corrected constant-potential surface-normal force agrees with Richardson-extrapolated finite differences of \(\Omega_{\mathrm{win}}\) to \(+1.8 \times 10^{-8}\) Ha/bohr, and a separate fixed-cell BFGS relaxation demonstrates transfer of all 24 full forces and the window-aligned energy to atomic motion.

\clearpage
\appendix
\counterwithin{table}{section}
\renewcommand{\thetable}{\Alph{section}\arabic{table}}
\renewcommand{\thesection}{Appendix \Alph{section}.}
\section{Native Input Keywords and Default Values}\label{appendix-a.-native-input-keywords-and-default-values}

The implicit electrolyte model in ICE-CP2K is disabled by default and must be activated explicitly in the input file. The bulk relative permittivity (RELATIVE\_\allowbreak{}PERMITTIVITY) and solvent activation threshold (EPS\_\allowbreak{}SCF) reside in the DFT\%SCCS section, while remaining electrolyte parameters reside in its model subsection; orbital-optimization and electron-number control options reside in DFT\%SCF\%OT and DFT\%SCF\%GCE, respectively. Table~\ref{tab:A1} summarizes the core native keywords, physical meanings, units, defaults, and applicability.

{\small\setlength{\tabcolsep}{4pt}
\begin{longtable}[]{@{}
  >{\raggedright\arraybackslash}p{(\linewidth - 6\tabcolsep) * \real{0.2545}}
  >{\raggedright\arraybackslash}p{(\linewidth - 6\tabcolsep) * \real{0.3064}}
  >{\raggedright\arraybackslash}p{(\linewidth - 6\tabcolsep) * \real{0.1714}}
  >{\raggedright\arraybackslash}p{(\linewidth - 6\tabcolsep) * \real{0.2678}}@{}}
\caption{Core native input keywords, default values, and applicability in ICE-CP2K.}\label{tab:A1}\\
\toprule\noalign{}
\begin{minipage}[b]{\linewidth}\raggedright
\textbf{Native Keyword}
\end{minipage} & \begin{minipage}[b]{\linewidth}\raggedright
\textbf{Meaning (Units)}
\end{minipage} & \begin{minipage}[b]{\linewidth}\raggedright
\textbf{Default}
\end{minipage} & \begin{minipage}[b]{\linewidth}\raggedright
\textbf{Applicability and Notes}
\end{minipage} \\
\midrule\noalign{}
\endfirsthead
\toprule\noalign{}
\begin{minipage}[b]{\linewidth}\raggedright
\textbf{Native Keyword}
\end{minipage} & \begin{minipage}[b]{\linewidth}\raggedright
\textbf{Meaning (Units)}
\end{minipage} & \begin{minipage}[b]{\linewidth}\raggedright
\textbf{Default}
\end{minipage} & \begin{minipage}[b]{\linewidth}\raggedright
\textbf{Applicability and Notes}
\end{minipage} \\
\midrule\noalign{}
\endhead
\bottomrule\noalign{}
\endlastfoot
CAVITY & Cavity type (LOCAL or NONLOCAL) & LOCAL & Verified \\
RELATIVE\_\allowbreak{}PERMITTIVITY & Bulk relative permittivity \(\varepsilon_b\) & 80.0 & In DFT\%SCCS (tested at 78.4) \\
NC & Cavity density threshold \(n_c\) (\AA{}\textsuperscript{\ensuremath{-}3}) & 0.0025 / 0.015\textsuperscript{a} & Verified \\
SIGMA & Cavity transition width \ensuremath{\sigma} (dimensionless) & 0.6 & Verified \\
TAU & Effective cavitation surface tension \ensuremath{\tau} (eV\ensuremath{\cdot}\AA{}\textsuperscript{\ensuremath{-}2}) & $5.25\times10^{-4}$ / $8.79\times10^{-4}$\,\textsuperscript{a} & C\textsuperscript{2} smoothing (\ensuremath{\eta} = 5\ensuremath{\times}10\textsuperscript{\ensuremath{-}5} bohr\textsuperscript{\ensuremath{-}1}) \\
DEBYE\_\allowbreak{}LENGTH & Debye screening length \(\lambda_D\) (\AA{}) & 0 (unset) & Mutually exclusive with positive C\_\allowbreak{}MOLAR \\
C\_\allowbreak{}MOLAR & Bulk salt concentration (mol\ensuremath{\cdot}L\textsuperscript{\ensuremath{-}1}) & 0 & Verified (tested at 1 M) \\
R\_\allowbreak{}ION / D\_\allowbreak{}ION & Ionic radius and packing diameter (\AA{}) & 4.0 / auto\textsuperscript{b} & Nonlinear ionic response \\
ION\_\allowbreak{}RESPONSE & Ionic response model (LINEAR or NONLINEAR) & LINEAR & Verified \\
LNLDIEL & Field-dependent nonlinear dielectric switch & F & Verified (\(\varepsilon_\infty\) = 1.78, \(n_{\mathrm{mol}}\) = 0.0335 \AA{}\textsuperscript{\ensuremath{-}3}, \(p_{\mathrm{mol}}\) = 0.50 e\ensuremath{\cdot}\AA{}) \\
OUTER\_\allowbreak{}UPDATE & Blockwise reaction-field update switch in OT & F & Linear dielectric; requires electronic OUTER\_\allowbreak{}SCF \\
OT\_\allowbreak{}TRIAL\_\allowbreak{}TANGENT / OT\_\allowbreak{}TANGENT\_\allowbreak{}EXTEND & OT line-search tangent trial (with rollback) and step correction & F & Neutral closed-shell local linear OT\textsuperscript{c} \\
PB\_\allowbreak{}CG\_\allowbreak{}TANGENT\_\allowbreak{}PROJECTION & Tangent-space projection of the preconditioned orbital gradient (DFT\%SCF\%OT) & F & Neutral closed-shell OT with nonlocal cavity and nonlinear dielectric (Sec.~2.2) \\
PB\_\allowbreak{}AXIS\_\allowbreak{}DERIVATIVES & Axiswise 1D FFTW spectral derivatives (reciprocal PCG) & F & Verified on orthorhombic grids \\
GCE\%METHOD & Constant-potential coupling mode & DIRECT & This work uses FIXED\_\allowbreak{}N (inner fixed-N SCF with fractional occupations, outer N updates) \\
GCE\%WINDOW\_\allowbreak{}REFERENCE & Dual-window electrolyte potential reference switch & F & Requires Fermi--Dirac smearing \\
GCE\%EPS\_\allowbreak{}MU & Outer chemical-potential root tolerance (eV) & 0.002 & Dual-window mode uses min(EPS\_\allowbreak{}MU, 2 meV); Fig.~\ref{fig:4} sets 0.0002 eV explicitly\textsuperscript{d} \\
\end{longtable}
}

Notes: \textsuperscript{a} Defaults for local and nonlocal cavities, respectively. \textsuperscript{b} Under nonlinear ionic response, D\_\allowbreak{}ION may be omitted only when R\_\allowbreak{}ION \textgreater{} 0 (automatically set to $d_{\mathrm{ion}} = 2^{5/6} R_{\mathrm{ION}}$); when R\_\allowbreak{}ION = 0, D\_\allowbreak{}ION must be specified explicitly (0 for point ions, positive for steric packing diameter; negative values raise an error). \textsuperscript{c} Tangent trials require CG/2PNT, OUTER\_\allowbreak{}UPDATE F, OUTER\_\allowbreak{}SCF TYPE NONE, equal inner and outer electronic EPS\_\allowbreak{}SCF thresholds, and DFT\%SCCS\%EPS\_\allowbreak{}SCF \ensuremath{\leq} 0. \textsuperscript{d} In the current input definition, GCE\%EPS\_\allowbreak{}MU defaults to 0.002 eV (while GCE\%EPS\_\allowbreak{}WORKFUNCTION defaults to 0.0002 eV); Fig.~\ref{fig:4} sets EPS\_\allowbreak{}MU = 0.0002 eV explicitly, and the fixed-W force difference and BFGS tests set EPS\_\allowbreak{}MU = 1\ensuremath{\times}10\textsuperscript{\ensuremath{-}6} eV. The limited-step Newton trial used in the water-covered MgO test (PB\_\allowbreak{}TAIL\_\allowbreak{}NEWTON) belongs to an archived experimental implementation and is not accepted by the standard input parser.

\section{Computational Settings}\label{appendix-b.-computational-settings}

The planar PB benchmarks in Figs.~\ref{fig:2}a and 2b use a \(2 \times 2 \times 288\) bohr periodic cell with a prescribed Gaussian charge sheet, refining the normal-direction grid without solving electronic structure. All five neutral molecules in Fig.~\ref{fig:3} are evaluated at the \(\Gamma\) point in 16 \AA{} cubic cells using PBE \cite{perdew1996}, GTH pseudopotentials, and TZV2P-MOLOPT-GTH basis sets without D3 dispersion at a 500/50 Ry cutoff; the five-point H\textsubscript{2}O finite-difference force test uses an 8 \AA{} cubic cell at 200/50 Ry. Selected computational settings for the validation benchmarks---including grids, occupations, cutoffs, and electronic/PB tolerances---are summarized in Table~\ref{tab:B1}.

{\small\setlength{\tabcolsep}{4pt}
\begin{longtable}[]{@{}
  >{\raggedright\arraybackslash}p{(\linewidth - 6\tabcolsep) * \real{0.1921}}
  >{\raggedright\arraybackslash}p{(\linewidth - 6\tabcolsep) * \real{0.2233}}
  >{\raggedright\arraybackslash}p{(\linewidth - 6\tabcolsep) * \real{0.2493}}
  >{\raggedright\arraybackslash}p{(\linewidth - 6\tabcolsep) * \real{0.3353}}@{}}
\caption{Selected computational settings for the validation benchmarks (ICE-CP2K cutoffs given as CUTOFF/REL\_\allowbreak{}CUTOFF in Ry; JDFTx wavefunction/density cutoffs in Ha).}\label{tab:B1}\\
\toprule\noalign{}
\begin{minipage}[b]{\linewidth}\raggedright
\textbf{Benchmark}
\end{minipage} & \begin{minipage}[b]{\linewidth}\raggedright
\textbf{Cell / Grid}
\end{minipage} & \begin{minipage}[b]{\linewidth}\raggedright
\textbf{Electronic-Structure Method}
\end{minipage} & \begin{minipage}[b]{\linewidth}\raggedright
\textbf{Electrolyte and Tolerances}
\end{minipage} \\
\midrule\noalign{}
\endfirsthead
\toprule\noalign{}
\begin{minipage}[b]{\linewidth}\raggedright
\textbf{Benchmark}
\end{minipage} & \begin{minipage}[b]{\linewidth}\raggedright
\textbf{Cell / Grid}
\end{minipage} & \begin{minipage}[b]{\linewidth}\raggedright
\textbf{Electronic-Structure Method}
\end{minipage} & \begin{minipage}[b]{\linewidth}\raggedright
\textbf{Electrolyte and Tolerances}
\end{minipage} \\
\midrule\noalign{}
\endhead
\bottomrule\noalign{}
\endlastfoot
Planar PB (Figs.~\ref{fig:2}a, 2b) & 2\ensuremath{\times}2\ensuremath{\times}288 bohr, \(N_z = 1024\)--4096 & Prescribed Gaussian charge sheet (\ensuremath{\sigma} = 0.6 bohr) & \(\varepsilon_b\) = 78.4, 1 M, 298 K, ion-free gap \ensuremath{\pm}4.5 bohr \\
Gouy--Chapman test & \(N_z = 8192\), \(L_z = 8\) bohr + 48 \(\lambda_D\) & Prescribed planar charge & Point ions, 0.1 M, 298 K, 0.2 V; nominal gap half-width 4 bohr \\
Molecular solvation (Figs.~\ref{fig:3}a, 3b) & 16 \AA{} cubic cell, 500/50 Ry & OT CG/2PNT (FULL\_\allowbreak{}ALL), TZV2P, 10\textsuperscript{\ensuremath{-}7} & Local linear, 1 M. ICE-CP2K: 298.15 K, PB 10\textsuperscript{\ensuremath{-}6}; JDFTx: 298 K, GBRV, 30/150 Ha (H\textsubscript{2}O: 35/175 Ha) \\
H\textsubscript{2}O five-point force check & 8 \AA{} cubic cell, 200/50 Ry & OT CG/2PNT, atomic-guess cold start, 10\textsuperscript{\ensuremath{-}9} & Nonlocal cavity, nonlinear dielectric, \(\lambda_D\) = 3 \AA{}, \ensuremath{\tau} = 0, tangent projection, PB 10\textsuperscript{\ensuremath{-}10} \\
MgO(100) slabs (Figs.~\ref{fig:3}c, \ref{fig:3}d) & 96 / 102 atoms, PBE-D3 (clean: 500/50 Ry) & OT CG/2PNT, 64 MPI ranks, electronic tol. 10\textsuperscript{\ensuremath{-}7} & Local linear, 1 M, PB 10\textsuperscript{\ensuremath{-}6}. Clean: tangent trials; water-covered: blockwise + archived late-SCF Newton fallback \\
Pt(111) slab & 4\ensuremath{\times}4 in-plane, 4 layers (64 atoms), a = 3.92 \AA{}, 15 \AA{} per side & Diagonalization with Fermi--Dirac smearing (300 K), 600/60 Ry & Local linear, 1 M, neutral fixed-charge single point, \ensuremath{\tau} = 0 \\
Al\textsubscript{8}(100) fixed-\ensuremath{\mu} GCE & 5.73\ensuremath{\times}5.73\ensuremath{\times}17 \AA{}, 150/40 Ry & Diagonalization with Fermi--Dirac smearing (1500 K), DZVP-SR, 10\textsuperscript{\ensuremath{-}8} & Local cavity, finite-size ions, \(\lambda_D\) = 3 \AA{}, PB 10\textsuperscript{\ensuremath{-}8}, explicit EPS\_\allowbreak{}MU = 2\ensuremath{\times}10\textsuperscript{\ensuremath{-}4} eV \\
Al\textsubscript{8}(100) dual-window (Fig.~\ref{fig:4}) & 5.73\ensuremath{\times}5.73\ensuremath{\times}20 \AA{}, 150/40 Ry & Diagonalization with Fermi--Dirac smearing (1500 K), DZVP-SR, 10\textsuperscript{\ensuremath{-}8} & Local cavity, finite-size ions, 1 M, dual windows, PB 10\textsuperscript{\ensuremath{-}8}, explicit EPS\_\allowbreak{}MU = 2\ensuremath{\times}10\textsuperscript{\ensuremath{-}4} eV \\
Mirror-symmetric Li (Sec. 3.2) & Periodic cell, mirror-plane \& off-mirror (2.7, 2.8, 5.1 \AA{}) coordinates & Diagonalization (atomic guess \& restart, 1/2/4 MPI ranks) & Local linear electrolyte; surface tension \ensuremath{\tau}, 10\ensuremath{\tau}, and \ensuremath{\tau} = 0; C\textsuperscript{2} smoothing \ensuremath{\eta} = 5\ensuremath{\times}10\textsuperscript{\ensuremath{-}5} bohr\textsuperscript{\ensuremath{-}1} \\
H\textsubscript{2}O smoothing energy shift (Sec. 3.2) & 8 \AA{} cubic cell & OT fixed-N single point & Nonzero surface tension \ensuremath{\tau}; direct comparison of unsmoothed vs. C\textsuperscript{2}-smoothed (\ensuremath{\eta} = 5\ensuremath{\times}10\textsuperscript{\ensuremath{-}5} bohr\textsuperscript{\ensuremath{-}1}) area integrand \\
Al\textsubscript{8}(100) force FD \& fixed-cell BFGS & 5.73\ensuremath{\times}5.73\ensuremath{\times}20 \AA{}, 150/40 Ry & Diagonalization, Fermi--Dirac (1500 K), DZVP-SR, 10\textsuperscript{\ensuremath{-}8} & Fixed-N 5-point FD (\(h = 0.001, 0.0005\) bohr); fixed-W central FD (\(h = 0.02, 0.01\) bohr) and fixed-cell BFGS with EPS\_\allowbreak{}MU = 1\ensuremath{\times}10\textsuperscript{\ensuremath{-}6} eV, PB 10\textsuperscript{\ensuremath{-}8} \\
\end{longtable}
}

\section{Molecular Solvation-Energy Details}\label{appendix-c.-molecular-solvation-energy-details}

Each molecular solvation energy is computed as the electronic energy difference between a 1 M local linear electrolyte (\(\varepsilon_b\) = 78.4) and vacuum at the same fixed geometry, including cavity surface energy and excluding thermal and standard-state corrections. Table~\ref{tab:C1} reports signed solvation-energy differences for ICE-CP2K relative to JDFTx LinearPCM; the H\textsubscript{2}O benchmark is evaluated separately from the five neutral molecules in Fig.~\ref{fig:3} and excluded from the five-molecule mean absolute difference.

{\small\setlength{\tabcolsep}{4pt}
\begin{longtable}[]{@{}
  >{\raggedright\arraybackslash}p{(\linewidth - 2\tabcolsep) * \real{0.4674}}
  >{\raggedright\arraybackslash}p{(\linewidth - 2\tabcolsep) * \real{0.5326}}@{}}
\caption{Fixed-geometry solvation-energy differences in a 1 M local linear electrolyte (ICE-CP2K minus JDFTx LinearPCM, in meV).}\label{tab:C1}\\
\toprule\noalign{}
\begin{minipage}[b]{\linewidth}\raggedright
\textbf{Molecule}
\end{minipage} & \begin{minipage}[b]{\linewidth}\raggedright
\textbf{$\Delta E_{\mathrm{solv}}(\mathrm{ICE\text{-}CP2K}) - \Delta E_{\mathrm{solv}}(\mathrm{JDFTx})$ (meV)}
\end{minipage} \\
\midrule\noalign{}
\endfirsthead
\toprule\noalign{}
\begin{minipage}[b]{\linewidth}\raggedright
\textbf{Molecule}
\end{minipage} & \begin{minipage}[b]{\linewidth}\raggedright
\textbf{$\Delta E_{\mathrm{solv}}(\mathrm{ICE\text{-}CP2K}) - \Delta E_{\mathrm{solv}}(\mathrm{JDFTx})$ (meV)}
\end{minipage} \\
\midrule\noalign{}
\endhead
\bottomrule\noalign{}
\endlastfoot
Acetone & \ensuremath{-}2.266 \\
Ethane & \ensuremath{-}2.688 \\
Methane & \ensuremath{-}3.078 \\
Propane & \ensuremath{-}4.103 \\
Dimethyl ether & \ensuremath{-}7.120 \\
Mean absolute difference (five neutral molecules) & 3.851 \\
H\textsubscript{2}O (separate benchmark, JDFTx 35/175 Ha) & \ensuremath{-}3.006 \\
\end{longtable}
}

\section{\texorpdfstring{Model Scope and Input Compatibility\\Constraints}{Model Scope and Input Compatibility Constraints}}\label{appendix-d.-model-scope-and-input-compatibility-constraints}

Table~\ref{tab:D1} summarizes the validated coupling conditions and the input combinations covered by this study, including the restrictions on electronic, atomic, and cell degrees of freedom.

{\small\setlength{\tabcolsep}{4pt}
\begin{longtable}[]{@{}
  >{\raggedright\arraybackslash}p{(\linewidth - 2\tabcolsep) * \real{0.1900}}
  >{\raggedright\arraybackslash}p{(\linewidth - 2\tabcolsep) * \real{0.8100}}@{}}
\caption{Electrolyte models and their coupling conditions with electronic, atomic, and cell degrees of freedom.}\label{tab:D1}\\
\toprule\noalign{}
\begin{minipage}[b]{\linewidth}\raggedright
\textbf{Capability}
\end{minipage} & \begin{minipage}[b]{\linewidth}\raggedright
\textbf{Specification and Coupling Conditions}
\end{minipage} \\
\midrule\noalign{}
\endfirsthead
\toprule\noalign{}
\begin{minipage}[b]{\linewidth}\raggedright
\textbf{Capability}
\end{minipage} & \begin{minipage}[b]{\linewidth}\raggedright
\textbf{Specification and Coupling Conditions}
\end{minipage} \\
\midrule\noalign{}
\endhead
\bottomrule\noalign{}
\endlastfoot
Cavity & Local model uses a single switching function; nonlocal model uses a two-stage construction for solvent, ion, dielectric, and cavitation-surface shape functions. \\
Dielectric response & Linear permittivity; field-dependent nonlinear model incorporating Langevin dipole orientation and induced electronic polarization. \\
Ionic response & Linear Debye--H\"uckel screening; finite-size nonlinear ions; point-ion limit. \\
Atomic forces & Fixed-\(N\) partial force \(\mathbf{F}_{N}\) includes the GPW basis response and core-density derivatives. The full dual-window constant-potential force additionally includes the Sec. 2.4 reference-potential response and must be enabled separately; it supports local cavities, linear dielectrics without polarization smearing, and finite-size saline electrolytes within spin-restricted GPW with Fermi--Dirac occupations, with the stress calculation disabled. \\
Constant potential & Fixed chemical potential; dual-window electrolyte referencing; safeguarded secant and bisection outer loop. \\
Electronic solver & Integer-occupation OT for gapped fixed-N systems; fixed-electron-number spin-unrestricted calculations allow total spin-magnetization relaxation. Dual-window constant-potential calculations support Fermi--Dirac occupations via diagonalization (\(\Gamma\)-point and multi-\(k\)-point) or fractional-occupation OT (\(\Gamma\)-point). \\
Atomic coordinates and cell & Constant-potential geometry optimization and microcanonical molecular dynamics use the full dual-window force without space-group constraints, reconverging electron count and reaction field at every step (fixed-cell BFGS minimization is demonstrated in Sec.~3.3). Variable-cell calculations additionally require the solvent stress tensor. \\
Restarts & Recovers accepted fractional electron number and compatible PB potential fields across single-point and trajectory restarts. Fig.~\ref{fig:4}b supplies the electron count explicitly, while Sec. 3.3 separately verifies automatic recovery from the saved state. \\
\end{longtable}
}

The electrolyte model operates strictly within GPW and is incompatible with GAPW, GAPW\_\allowbreak{}XC, or ADMM; saline PB requires three-dimensional periodic boundary conditions. Dual-window constant-potential calculations require fractional occupations and are mutually exclusive with integer-occupation OT, ROKS, MOM, ET\_\allowbreak{}COUPLING, and frozen-field blockwise updates (OUTER\_\allowbreak{}UPDATE). Under nonlinear ionic response, setting the ionic radius to zero requires an explicit packing diameter. Reading and writing PB potential files requires ionic screening and is restricted to linear dielectrics without polarization smearing.

The code generally uses \(\Delta N=N-N_{\mathrm{ref}}\), with \(N_{\mathrm{ref}}=N_{\mathrm{core}}-Q_{\mathrm{in}}\), where \(Q_{\mathrm{in}}\) is the input cell charge in units of \(e\). The effect of shifting the potential zero for a charged input cell was not tested.

In the benchmarks reported here, Sec.~3.1 verifies the fixed-\(N\) partial force via Al finite differences, and Sec.~3.3 verifies fixed-geometry dual-window referencing, the surface-normal component of the full dual-window constant-potential force (\(h = 0.02\) and \(0.01\) bohr), and five-geometry fixed-cell BFGS relaxation of Al\textsubscript{8} using all 24 full forces. Variable-cell solvent stress responses are outside the scope of these fixed-cell benchmarks.

\typeout{get arXiv to do 4 passes: Label(s) may have changed. Rerun}

\begin{thebibliography}{16}
\bibitem{andreussi2012} O. Andreussi, I. Dabo, and N. Marzari, Revised self-consistent continuum solvation in electronic-structure calculations, J. Chem. Phys. 136, 064102 (2012).

\bibitem{andreussi2019} O. Andreussi et al., Solvent-Aware Interfaces in Continuum Solvation, J. Chem. Theory Comput. 15, 1996--2009 (2019).

\bibitem{gunceler2013} D. Gunceler et al., The importance of nonlinear fluid response in joint density-functional theory studies of battery systems, Modell. Simul. Mater. Sci. Eng. 21, 074005 (2013).

\bibitem{borukhov1997} I. Borukhov, D. Andelman, and H. Orland, Steric Effects in Electrolytes: A Modified Poisson--Boltzmann Equation, Phys. Rev. Lett. 79, 435--438 (1997).

\bibitem{letchworth2012} K. Letchworth-Weaver and T. A. Arias, Joint density functional theory of the electrode-electrolyte interface: Application to fixed electrode potentials, interfacial capacitances, and potentials of zero charge, Phys. Rev. B 86, 075140 (2012).

\bibitem{sundararaman2017gc} R. Sundararaman, W. A. Goddard III, and T. A. Arias, Grand canonical electronic density-functional theory: Algorithms and applications to electrochemistry, J. Chem. Phys. 146, 114104 (2017).

\bibitem{sundararaman2017jdftx} R. Sundararaman et al., JDFTx: Software for joint density-functional theory, SoftwareX 6, 278--284 (2017).

\bibitem{kuhne2020} T. D. K\"uhne et al., CP2K: An electronic structure and molecular dynamics software package --- Quickstep: Efficient and accurate electronic structure calculations, J. Chem. Phys. 152, 194103 (2020).

\bibitem{vandevondele2003ot} J. VandeVondele and J. Hutter, An efficient orbital transformation method for electronic structure calculations, J. Chem. Phys. 118, 4365--4369 (2003).

\bibitem{chai2025} Z. Chai and S. Luber, Functional analytic derivation and CP2K implementation of the SCCS model based on the solvent-aware interface, Comput. Phys. Commun. 311, 109563 (2025).

\bibitem{chai2024} Z. Chai and S. Luber, Grand Canonical Ensemble Approaches in CP2K for Modeling Electrochemistry at Constant Electrode Potentials, J. Chem. Theory Comput. (2024), doi:10.1021/acs.jctc.4c00671.

\bibitem{grahame1947} D. C. Grahame, The Electrical Double Layer and the Theory of Electrocapillarity, Chem. Rev. 41, 441--501 (1947).

\bibitem{york1999} D. M. York and M. Karplus, A smooth solvation potential based on the conductor-like screening model, J. Phys. Chem. A 103, 11060--11079 (1999).

\bibitem{scalmani2010} G. Scalmani and M. J. Frisch, Continuous surface charge polarizable continuum models of solvation. I. General formalism, J. Chem. Phys. 132, 114110 (2010).

\bibitem{melander2024} M. M. Melander, T. Wu, T. Weckman, and K. Honkala, Constant inner potential DFT for modelling electrochemical systems under constant potential and bias, npj Comput. Mater. 10, 5 (2024).

\bibitem{perdew1996} J. P. Perdew, K. Burke, and M. Ernzerhof, Generalized Gradient Approximation Made Simple, Phys. Rev. Lett. 77, 3865--3868 (1996).
\end{thebibliography}
\end{document}